\documentclass[11pt,letterpaper]{article}
\usepackage[letterpaper,margin=1in]{geometry}
\usepackage[T1]{fontenc}
\usepackage{amsmath,amssymb,amsthm,mathtools}
\usepackage{booktabs,array,tikz}
\usetikzlibrary{arrows.meta}
\definecolor{railA}{HTML}{13557B}
\definecolor{railB}{HTML}{B64C00}
\definecolor{railC}{HTML}{157353}
\usepackage[colorlinks=true,allcolors=railA]{hyperref}
\hypersetup{pdftitle={Weighted Distance Preservers via Four-Path Tail Swaps}}
\newtheorem{theorem}{Theorem}
\newtheorem{lemma}[theorem]{Lemma}
\newtheorem{corollary}[theorem]{Corollary}
\newtheorem{proposition}[theorem]{Proposition}
\theoremstyle{definition}

\newcommand{\one}{\mathbf{1}}
\newcommand{\J}{\mathbf J}
\newcommand{\F}{\mathbb F}

\newcommand{\cut}{\square}
\newcommand{\ls}{\log^*}
\newcommand{\ceil}[1]{\left\lceil #1\right\rceil}
\newcommand{\floor}[1]{\left\lfloor #1\right\rfloor}
\newcommand{\norm}[1]{\left\|#1\right\|}
\newcommand{\ip}[2]{\langle #1,#2\rangle}
\newcommand{\cP}{\mathcal P}
\newcommand{\cR}{\mathcal R}
\newcommand{\cF}{\mathcal F}
\newcommand{\ellog}{\ell}
\newcommand{\arx}[1]{\href{https://arxiv.org/abs/#1}{arXiv:#1}}
\newcommand{\doi}[1]{\href{https://doi.org/#1}{doi:#1}}
\hypersetup{pdfauthor={Peiyuan Lin}}
\begin{document}
\begin{center}
{\LARGE\bfseries Weighted Distance Preservers via Four-Path Tail Swaps\par}
\medskip
{\large Peiyuan Lin}
\end{center}

\begin{abstract}
How many edges are required to preserve exact shortest-path distances among $p$ demand pairs in an $n$-vertex graph with arbitrary positive real edge weights? When $p = \Theta(n)$, the classical branching upper bound $O(n\sqrt{p}) = O(n^{3/2})$ has stood unimproved for weighted graphs, and in fact a union of consistently chosen shortest paths (even allowing ties) can still have $\Theta(n^{3/2})$ edges. We break this barrier across all three standard graph models: every inclusion-minimal exact distance preserver has at most $O(n^{3/2}\sqrt{\ln\ln n / \ln n})$ edges in undirected graphs and directed acyclic graphs, and at most $O(n^{3/2}/(1+\ls n)^{1/4})$ arcs in general directed graphs.

Our proof forces a balanced four-path tail exchange by extracting three synchronized matchings across successive windows along the demand paths. When pairwise intersection multiplicities are bounded, maximizing an energy functional with a logarithmic family-size penalty yields a single large subfamily supporting all three matchings simultaneously, avoiding union-bound losses from six-edge cut-norm replacements. When multiplicities are unbounded in general digraphs, we combine simultaneous equal-measure weak-regularity partitions of the support matrices with second-moment control of pairwise intersection counts. Complementary finite-field affine constructions establish tight thresholds in full-translation models and an $\Omega(n^{4/3})$ lower bound at linear demand.
\end{abstract}

\section{Introduction: What Uniqueness Buys}
An exact distance preserver only needs to retain \emph{some} shortest path for each requested demand pair, whereas an arbitrary pre-selected list of routes can consume far more edges---even when every route is simultaneously shortest and the collection is closed under subpaths. Our main result quantifies the exact structural savings gained by selecting routes via a single consistent tie-breaking perturbation of the edge weights.

Formally, an \emph{exact distance preserver} of an edge-weighted graph is a spanning subgraph that retains the original edge lengths and preserves the shortest-path distance for every demand pair; it is \emph{inclusion-minimal} if deleting any edge strictly increases at least one requested distance. Write $D_{\mathcal G}(n,p)$ for the worst-case minimum number of edges required to preserve distances among $p \ge 1$ distinct reachable demand pairs on $n \ge 2$ vertices in graph class $\mathcal G$. Setting $\ellog(x)=\ln(2+x)$ and $\Phi(x)=\ln(e+\ellog(x))/\ellog(x)$ (so $\Phi(x)\sim\ln\ln x/\ln x$), and letting $\ls x$ denote the iterated base-two logarithm, our main theorem improves the classical weighted upper bounds across undirected graphs, DAGs, and general digraphs.

\begin{theorem}[Weighted distance preservers]\label{thm:main}
For undirected graphs and for directed acyclic graphs,
\[
 D_{\mathcal G}(n,p)=O\!\left(\min\left\{n\sqrt p,\,
 n+p\sqrt n\,\Phi(p/\sqrt n)^{1/2}\right\}\right).
\]
For arbitrary directed graphs,
\begin{align*}
 D_{\to}(n,p)&=O\!\left(n+p n^{2/3}\Phi(p/n^{1/3})^{1/3}\right),\\
 D_{\to}(n,p)&=O_{C_0}\!\left(\frac{n\sqrt p}{(1+\ls p)^{1/4}}\right)
                 \qquad (1\le p\le C_0n,\ C_0\ge1\text{ fixed}).
\end{align*}
Every bound holds for every inclusion-minimal preserver in the stated class.
\end{theorem}

In particular, at $p=\Theta(\sqrt n)$ the first directed bound yields $O(n^{7/6}(\ln\ln n/\ln n)^{1/3})$, while at linear demand $p=\Theta(n)$ the second bound breaks the $O(n^{3/2})$ branching barrier; an affine construction in Section~\ref{sec:affine} still requires $\Omega(n^{4/3})$ edges at linear demand.

\paragraph{Organization.}
The main proof is entirely finite-dimensional: Section~\ref{sec:potential} presents the bounded-multiplicity logarithmic-potential argument (requiring no regularity partition), Section~\ref{sec:table} develops a simultaneous equal-measure version of Frieze--Kannan weak regularity~\cite{FK} for general digraphs, and Section~\ref{sec:affine} analyzes finite-field affine thresholds. Appendix~\ref{sec:cut} provides the product-test identity used in Section~\ref{sec:table} alongside a separate cut-norm derivation; Appendices~\ref{sec:flow}--\ref{sec:grid} treat arc-cut transport and complete route-system entropy counts independently.

\subsection{Models and comparisons}\label{sec:models}
Graphs are finite and simple, with arbitrary positive real edge lengths.
Opposite arcs are allowed in digraphs. A demand specifies distinct endpoints,
ordered in digraphs and unordered otherwise. Its route is a simple path.
Only the $p$ generating demands are charged. Closing the routes under
contiguous subpaths adds no charge.

\emph{Ordered consistency} means agreement between any two common vertices
visited in the same order. \emph{Segment consistency} means that the whole
intersection, if nonempty, is one common segment, possibly read backwards.
The usual undirected subpath rule implies segment consistency by taking
the first and last common vertices. The two notions agree on a DAG, since
opposite orders would form a directed closed walk.

Let $C,T,U$ be the maximum sizes of route unions in a fixed model, subject
respectively to consistency, consistency with simultaneous shortestness
(ties allowed), and simultaneous unique shortestness with the stated
consistency. Always count actual edges or arcs.

\begin{proposition}\label{prop:equiv}
With segment consistency for undirected graphs and DAGs, and ordered
consistency for arbitrary digraphs, $D_{\mathcal G}=U$. The same worst case
is obtained by maximizing over inclusion-minimal preservers.
\end{proposition}
\begin{proof}
Every edge of a unique shortest route is necessary. Conversely, restrict to
any inclusion-minimal preserver and number its edges from zero. Minimize
original length first and the sum of the corresponding powers of two second.
Distinct simple paths for fixed endpoints have distinct edge sets. There
are finitely many comparisons, so adding a sufficiently small positive
multiple of these powers preserves every strict comparison. The new unique
routes satisfy the required subpath rule, since replacing a subpath and
erasing positive cycles cannot improve or tie a unique optimum. Their union
preserves the original distances and hence exhausts the minimal preserver.
\end{proof}

\paragraph{Prior work.}
Coppersmith and Elkin~\cite{CE} gave the weighted undirected branching
bounds $O(\min\{n+p\sqrt n,n\sqrt p\})$. See also Table~1 and Theorem~1
of~\cite{B17} for the directed $O(n\sqrt p)$ baseline and Bodwin's
$O(n+pn^{2/3})$ bound. Bodwin and Vassilevska Williams~\cite{BW,BWfull}
already matched the consistency bound using affine lines and proved
$O((np)^{2/3}+np^{1/3})$ for unweighted undirected graphs.
For that same unweighted class, Green-Maimon and Parter~\cite[Theorem~1.2]{GMP}
give $O(n+(np\log n)^{2/3})$ for every inclusion-minimal preserver.

Bodwin's octahedral example~\cite[Theorem~1.5 and Figures~2--3]{B19}
is the six-vertex core of our exchange. We prove that large weighted
systems force its three ordered matchings even with extra intersections.
Section~\ref{sec:affine} quantifies how many of the affine routes can
be unique. Appendices~\ref{sec:flow}--\ref{sec:grid} give complementary
results on flow tests and all-pairs counting.

The distinction between these quantities is asymptotic. In the segment
model, Proposition~\ref{prop:baseline} gives $C,T=\Theta(p\sqrt n)$
whenever $\sqrt n=o(p)$ and $p=O(n)$. Theorem~\ref{thm:main} gives
$U=o(p\sqrt n)$ throughout this range. In general digraphs the same
separation at $p=\Theta(n)$ follows from the second directed bound.

\section{Claimed tails and a balanced exchange}\label{sec:swap}
Order the routes arbitrarily. In the segment model assign each underlying
edge to the first route using it, ignoring direction for the assignment.
Orient each undirected route arbitrarily. Write $S_i$ for the set of tails
of the edges assigned to route $P_i$, $m_i=|S_i|$, $d(v)=|\{i:v\in S_i\}|$,
and $M=\sum_i m_i$. A directed segment system has at most $2M$ arcs.
In general digraphs assign each \emph{arc} separately, so $M$ counts arcs.
At any common claimed tail, the two outgoing edges differ.

In the segment model $|S_i\cap S_j|\le1$ for $i<j$. Along $P_j$ all
common vertices except the last leave by a common underlying edge, already
assigned by time $i$. Thus
\[
 \sum_v\binom{d(v)}2\le\binom p2,\qquad
 \sum_i\binom{m_i}2\le\binom n2,\qquad
 M\le\min\{n+p\sqrt n,\ p+n\sqrt p\}.
\]
The bounds follow by applying Cauchy--Schwarz to $(d-1)_+$ or $(m-1)_+$,
using $(x-1)_+^2\le2\binom x2$ for integral $x\ge0$.

\begin{lemma}[Three ordered matchings]\label{lem:swap}
On each of four distinct paths select three disjoint successive windows of
claimed tails. If the pairs $12,34$ meet at claimed tails in their first
windows, $13,24$ in their second and $14,23$ in their third, then the four
paths cannot all be uniquely shortest.
\end{lemma}

\begin{center}
\begin{tikzpicture}[x=1.42cm,y=.85cm,>={Stealth[length=4.6pt,width=4.2pt]},font=\small]
\foreach \i/\y in {1/3,2/2,3/1,4/0}{
 \draw[black!45,->] (0,\y) -- (7.7,\y);
 \node[left] at (0,\y) {$P_{\i}$};
 \node[right] at (7.7,\y) {$t_{\i}$};
}
\foreach \x/\aa/\bb/\col/\pair in {
 1/3/2/railA/12,1.8/1/0/railA/34,
 3.4/3/1/railB/13,4.2/2/0/railB/24,
 5.8/3/0/railC/14,6.6/2/1/railC/23}{
 \draw[\col,very thick,<->,shorten <=2pt,shorten >=2pt] (\x,\aa)--(\x,\bb);
 \foreach \y in {\aa,\bb} \fill[\col] (\x,\y) circle(2.1pt);
 \node[above,text=\col] at (\x,3.14) {$\pair$};
}
\foreach \x/\a/\b/\c/\d in {0.36/1/2/3/4,2.55/2/1/4/3,5/4/3/2/1,7.16/1/2/3/4}{
 \foreach \token/\y in {\a/3,\b/2,\c/1,\d/0}{
  \node[fill=white,inner sep=1.2pt] at (\x,\y) {$\token$};
 }}
\end{tikzpicture}

{\small Figure 1. Each vertical arrow joins two slots at the same physical
vertex. Numbers along the horizontal paths identify the travelling demands.
Unmarked crossings have no effect.}
\end{center}

\begin{proof}
Cut each path at its three chosen meetings and switch the continuing
segments at both meetings of each round. The operations within one round
use disjoint pairs of slots, even if two meetings have the same vertex.
The three permutations are the nonidentity elements of the Klein group
$V_4$. Their product $(12)(34)\,(13)(24)\,(14)(23)$ is the identity.
Thus each of the four new walks reaches its own terminal and every original
arc occurrence is used once. All four walks change at their first switch.
Each would have to cost strictly more, by uniqueness for a simple walk and
by positive cycle deletion otherwise. Their total cost is unchanged.
\end{proof}

\section{A common subset for three intersection matrices}\label{sec:potential}
The three windows induce three different graphs on the same path labels.
A dense region of one graph need not work for the other two. We select a
single set by charging for the logarithm of the fraction of labels lost.

\begin{lemma}[Simultaneous embedding]\label{lem:embed}
For $s$ labels let $z_i^j$ be vectors, $1\le j\le3$. In each color $j$
suppose $\norm{z_i^j}^2=H$ and distinct labels have inner product in
$[0,1]$. For all nonempty $S\subseteq[s]$ and every $j$ assume
\[
 \left\|\frac1{|S|}\sum_{i\in S} z_i^j\right\|^2\ge D,\qquad 0<D\le1 .
\]
Join distinct labels in color $j$ if their inner
product is positive. In the absence of the three matchings of
Lemma~\ref{lem:swap} on four distinct labels,
\[
                 s < H\exp\left(\frac{512}{D}\ln\frac{256e}{D^2}\right).
\]
\end{lemma}
\begin{proof}
Set $\delta=D^2/256$ and $\eta=D/(64\ln(e/\delta))$.
Suppose $s\ge (H/\delta)\exp(7/\eta)$.
Write $z_i=\bigoplus_j z_i^j$, $\mu_S=|S|^{-1}\sum_{i\in S}z_i$ and
$E(S)=\norm{\mu_S}^2$. Over nonempty sets of size at least $H$ maximize
\[
                    E(S)+\eta\ln |S|.
\]
Since $E(S)\le3(1+H/|S|)\le6$, comparison with the full set gives
$b=|S|\ge s\exp(-6/\eta)\ge H/\delta\ge256$, using $H\ge D$.

Take $U\subset S$, $\alpha=|U|/b\in[\delta,1/2]$, $V=S\setminus U$.
Both sets are admissible. By the variance identity and maximality,
\begin{align*}
 \alpha\norm{\mu_U-\mu_S}^2+(1-\alpha)\norm{\mu_V-\mu_S}^2
 &=\alpha E(U)+(1-\alpha)E(V)-E(S)\\
 &\le\eta\bigl[-\alpha\ln\alpha-(1-\alpha)\ln(1-\alpha)\bigr]\\
 &\le\eta\alpha\ln(e/\alpha).
\end{align*}
The last step uses $-(1-\alpha)\ln(1-\alpha)\le\alpha$.
After dividing by $\alpha$, each color satisfies
$\norm{\mu_U^j-\mu_S^j}\le\sqrt{\eta\ln(e/\delta)}=\sqrt D/8$.
For any two disjoint such sets $U,U'$ and $t=\norm{\mu_S^j}\ge\sqrt D$,
the density of color $j$ between them is at least
\[
 \ip{\mu_U^j}{\mu_{U'}^j}\ \ge\ t^2-t\sqrt D/4-D/64\ >\ D/2 .
\]
This uses the pointwise upper bound one on off-diagonal entries.

Start with four disjoint pools of $\lfloor b/4\rfloor\ge b/8$ labels.
For a target pool of size at least $\delta b$, fewer than $\delta b$
members of any other pool have fewer than $D/4$ times the target size
as neighbors of the required color. Otherwise take these bad labels as
$U$ in the density bound. Choose label 1 avoiding three bad sets and
restrict pools 2--4 to its prescribed neighborhoods. Each has size at
least $Db/32>2\delta b$. Choose label 2 avoiding two bad sets, leaving
pools 3 and 4 of size at least $D^2 b/128\ge\delta b$. Their required
edge exists. This contradicts absence of the pattern. Finally
$\ln(1/\delta)\le1/\eta$, so $7/\eta+\ln(1/\delta)\le8/\eta$.
\end{proof}

\section{Two logarithmic bounds}\label{sec:inversion}
Use $R=p/\sqrt n$ in the segment model and $R=p/n^{1/3}$ for general
digraphs. First take $R\ge R_0=\exp(e^{16})$, $L=\ln R$, $w=(\ln L)/L$.
A long route retains at least $3h$ claimed tails. Take its first $3h$
in successive windows of size $h$. If $D\ge4096w$, then
\[
 \frac{512}{D}\ln\frac{256e}{D^2}
 \le\frac{512}{4096w}\,2\ln L=L/4 ,
\]
since $256e\le(4096\ln L)^2$. Thus Lemmas~\ref{lem:swap} and
\ref{lem:embed} give $s\le H\sqrt R$ long routes whenever their
vectors meet the hypotheses. Subfamilies keep their original claims.

\paragraph{Segment consistency.}
Take $h=\ceil{64\sqrt{nw}}$. Window indicators satisfy
Lemma~\ref{lem:embed} with $H=h$ and $D=\min(1,h^2/n)\ge4096w$,
since every mean has coordinate sum $h$ and $4096w<1$.
Counting the original claims gives
\[
 M\le3ph+n+s\sqrt n\le n+4ph .
\]
As $p<n^2$, $L\le2\ln n$ and rounding changes the bound by a constant factor.
For smaller $R$, the elementary bound of Section~\ref{sec:swap} suffices,
since $\ellog(R)$ is bounded there. The other branch follows from $p\le n^2$.

\paragraph{Ordered consistency.}
If two paths claim both $u,v$, they visit them in opposite orders.
Otherwise the earlier vertex has the same outgoing arc on both paths.
Thus two vertices are co-claimed by at most two paths and any three paths
co-claim at most one vertex.
\begin{center}
\begin{tikzpicture}[x=1.06cm,y=.56cm,font=\small,>=Stealth]
\foreach \y/\pathlabel/\col in {2/i/railA,1/j/railB,0/k/railC}{
 \node[left,text=\col] at (-.15,\y) {$P_{\pathlabel}$};
 \draw[\col,thick,->] (0,\y)--(5,\y);}
\foreach \y/\a/\b in {2/u/v,1/v/u,0/u/v}{
 \node[circle,fill=white,draw,inner sep=1pt] at (1,\y) {$\a$};
 \node[circle,fill=white,draw,inner sep=1pt] at (3.8,\y) {$\b$};}
\foreach \y in {0,2}{\draw[railA,very thick,->] (1.23,\y)--(2.08,\y)
 node[right,fill=white,inner sep=1.5pt] {$e$};}
\node[right,align=left] at (5.4,1) {Figure 2. A third path must repeat one order.\\
Here $P_i,P_k$ would both claim arc $e$.};
\end{tikzpicture}
\end{center}
Double counting yields $\sum_i\binom{m_i}2\le2\binom n2$ and
$\sum_v\binom{d(v)}3\le\binom p3$. Using the previous square bound and
$(d-2)_+^3\le6\binom d3$ with H\"older gives
$M\le\min\{p+\sqrt2 n\sqrt p,2n+pn^{2/3}\}$, enough for $R<R_0$.

For $R\ge R_0$ let $d=w^{-1/3}/32\ge1$, $D_0=R/d$ and $h=\ceil{n^{2/3}/d}$.
Discard claims at vertices of degree below $D_0$, losing at most $nD_0$.
Each retained meeting of a fixed pair uses at least $D_0-2$ other path
labels, disjoint across meetings. Thus multiplicity is at most
$B=p/(D_0-2)\in[n^{1/3}d,2n^{1/3}d]$, since $D_0\ge4$.
Divide each window indicator by $\sqrt B$. Then
\[
 H=h/B\le2n^{1/3}/d^2,\qquad
 D=\min(1,h^2/(nB))\ge 1/(2d^3)=16384w.
\]
Lemma~\ref{lem:embed} gives $s\le H\sqrt R\le2p/d$.
Hence $M\le nD_0+3ph+2n+sn^{2/3}=O(n+pn^{2/3}/d)$.
Since $w\sim\Phi(R)$ and $\ln L=O(L^{2/3})$, the two savings also imply
the simpler factors $\ellog(R)^{-1/6}$ and $\ellog(R)^{-1/9}$, respectively.
\section{General digraphs near linear demand}\label{sec:finite}
A pair of paths can meet many times in reverse order. Rescaling all
multiplicities by their maximum can erase the density needed at $p=\Theta(n)$.
Instead we retain the full Gram matrices for quadratic forms and count
only with their bounded supports.

View an $s\times s$ matrix as a step function on $[0,1]^2$ with $s$
equal label intervals on each axis. All integrals use probability measure.
Write $G\succeq\rho\J$ if $\int g(x)G(x,y)g(y)\,dx\,dy\ge\rho(\int g)^2$
for all real step functions $g$. Here $\J$ is the constant one kernel.
This is the ordinary positive semidefinite order, by averaging $g$ on
the label intervals.

\begin{lemma}[Finite support bound]\label{lem:finite}
Suppose three symmetric nonnegative matrices on $s$ labels satisfy
$\norm{G_j}_2\le C$ and $G_j\succeq\rho\J$, where $0<\rho\le1\le C$.
Keep the diagonal of $W_j=\one[G_j>0]$. If their supports avoid the
matchings of Lemma~\ref{lem:swap} on four distinct labels, then
$\ls s=O((C/\rho)^2)$.
\end{lemma}

\subsection{From the support bound to the second directed estimate}
Let $p\le C_0n$ and set $c=\min(1,M/(n\sqrt p))$. We can assume $M>0$.
Sort $m_1\ge\cdots\ge m_p$ without reassigning arcs. By the two-vertex
count, $\sum_i m_i^2\le2n(n-1)+M\le3n^2$.
The first $\lfloor c^2p/64\rfloor$ terms sum to at most
$\sqrt3\,cn\sqrt p/8$. Since $\sum_{i=1}^p i^{-1/2}\le2\sqrt p$, there is an
\[
       s>c^2p/64 \qquad\text{with}\qquad m_s\ge cn/(4\sqrt s).
\]
Otherwise the remaining terms sum to less than $cn\sqrt p/2$.

Set $h=\floor{cn/(12\sqrt s)}$. If the unrounded quantity is below two,
$c<24\sqrt p/n\le24C_0/\sqrt p$. Otherwise $h\ge cn/(24\sqrt s)$.
On the first $s$ routes take three consecutive windows of $h$ claimed
tails each and let $z_i^j$ be their indicators. Put
$A_j(i,k)=\ip{z_i^j}{z_k^j}$ and $G_j=(s/n)A_j$. Centering each vector
by $(h/n)\one$ gives $G_j\succeq(sh^2/n^2)\J\succeq(c^2/576)\J$.
For fixed $j$ let $b_{uv}\le2$ count windows containing distinct $u,v$.
Including the diagonal,
\[
 \sum_{i,k}\binom{A_j(i,k)}2=\sum_{\{u,v\}} b_{uv}^2\le4\binom n2,\qquad
 \norm{G_j}_2^2=\frac1{n^2}\sum_{i,k} A_j(i,k)^2\le8+C_0^2,
\]
using $a^2\le4\binom a2+1$ for nonnegative integers.
Apply Lemma~\ref{lem:finite} with $C=\sqrt{8+C_0^2}$, $\rho=c^2/576$.
Lemma~\ref{lem:swap} rules out the pattern. Hence
$\ls p\le\ls(64s/c^2)=O_{C_0}(c^{-4})$, by bounding a product by its
larger factor squared. This gives the desired estimate if $c<1$.
For $c=1$ the iterated logarithm is bounded and $M\le p+\sqrt2 n\sqrt p$
suffices.

\subsection{Two nested equal-measure partitions}\label{sec:table}
We prove Lemma~\ref{lem:finite}. Write $K_{\cP}$ for the averages of $K$
on the products of cells of $\cP$. This orthogonal projection preserves
the semidefinite lower bound, by averaging the test function.
Let $\norm{K}_{\cut}=\sup_{A,B}|\int_{A\times B}K|$ be the cut norm.
A rectangle test extends to a product of two $[0,1]$-valued functions by
integrating over their level sets, as detailed in Appendix~\ref{sec:cut}.

\begin{center}
{\small\renewcommand{\arraystretch}{1.16}
\begin{tabular}{@{}ll@{}}
\toprule
Parameter fixed from the coarse size $d$ & Role in the proof\\
\midrule
$H=dC,\quad T=8HC^2/\rho^2$ & Coarse entry bound and clipping level\\
$\lambda=\rho^2/(4T),\quad a=\rho^2/(4T^2)$ & Intensity and area of overlap\\
$b=\lambda^2a/(4C^2),\quad u=\rho^2/C^2$ & Support and third-color estimates\\
$t(d)=b^4u^5(a/2)^{16}$ & Lower bound before replacing six edges\\
$\eta=\eta(d)=t(d)/12$ & Cut error per color\\
$R=4^{\lceil48/\eta^2\rceil},\quad L=\lceil8R/\eta\rceil$ & At most $R$ pieces per cell, then $L$ equal parts\\
$N=1+\lceil8C^2/\rho^2\rceil$ & Maximum number of refinement stages\\
\bottomrule
\end{tabular}}
\par\smallskip

{\small Table 1. Every choice for the next partition is made before inspecting
its averages. Here $H$ and $R$ are local to the partition argument.}
\end{center}

\paragraph{Equitable refinement.}
Starting from a partition $\cP$ into $d$ equal parts, refine by a witness
rectangle whenever some $W_i$ differs from its current projection in cut
norm by more than $\eta/4$. Split each cell by both witness sets.
The new projection minus the old one has integral of absolute value
greater than $\eta/4$ on the witness rectangle, so its squared norm exceeds
$\eta^2/16$. Orthogonality increases the total projected energy by at least
this much. The total is at most three, so the resulting partition
$\mathcal Q$ has at most $R$ pieces per old cell.

Cut from each piece as many parts of measure $1/(dL)$ as possible.
Pool leftovers within each old cell and cut them into parts of the same
size, obtaining a refinement $\cR$ of $\cP$. Leftovers have total measure
at most $R/L\le\eta/8$. For $U=(W_i)_{\mathcal Q}$, the difference
$U-U_{\cR}$ is supported where at least one coordinate belongs to a
leftover, of area at most $\eta/4$. Projection contracts cut norm since a
rectangle test becomes a product test. Therefore
\[
 \norm{W_i-(W_i)_{\cR}}_{\cut}
 \le2\norm{W_i-U}_{\cut}+\norm{U-U_{\cR}}_1\le3\eta/4\le\eta .
\]
All witnesses can be chosen as unions of current atoms intersected with
label intervals, by separate linearity. Only finitely many cuts are needed.

\paragraph{Choosing neighbors.}
Iterate from the one-cell partition. The projected energies for $G_1,G_2$
sum to at most $2C^2$. Among the first $N$ steps there is a consecutive
pair $\cP,\cR$ with $\sum_{i=1,2}\norm{D_i-B_i}_2^2\le\rho^2/4$,
where $B_i=(G_i)_{\cP}$, $D_i=(G_i)_{\cR}$. This follows by summing
orthogonal increments. In what follows $d=|\cP|$.

\subsection{From positive semidefiniteness to a colored copy}\label{sec:psd}
Since a coarse cell product has area $d^{-2}$, $0\le B_i\le H$.
Also $\int B_1B_2\ge\rho^2$. Indeed the Frobenius inner product of two
positive semidefinite matrices is nonnegative by the trace formula
$\operatorname{tr}(XY)=\operatorname{tr}(X^{1/2}YX^{1/2})$. Expand each
$B_i$ as $\rho\J+(B_i-\rho\J)$ and apply this fact to all three other terms.

Clip $P_i=\min(D_i,T)$ for $i=1,2$. Then
$\int(D_i-P_i)\le C^2/T$ and clipping decreases the distance to $B_i$.
Since $\int B_i(D_j-B_j)=0$, expansion around $B_1,B_2$ gives
\begin{align*}
 \int P_1P_2
 &\ge \rho^2-\sum_{i\ne j\in\{1,2\}}\int B_i(D_j-P_j)
        -\tfrac12\sum_{i=1,2}\norm{P_i-B_i}_2^2\\
 &\ge \rho^2-2HC^2/T-\rho^2/4\ \ge\ \rho^2/2 .
\end{align*}
The region where both $P_i\ge\lambda$ has measure at least $a$, since
the product elsewhere is at most $\lambda T=\rho^2/4$.
Remove cells with $Q_i=(G_i^2)_{\cR}>4C^2/a$ for either $i=1,2$,
losing at most $a/2$ by Markov's inequality. Write $F$ for the indicator
of the symmetric region left. For $V_i=(W_i)_{\cR}$, Cauchy--Schwarz
on each cell gives $D_i^2\le Q_iV_i$. Thus $V_1,V_2\ge b$ on $F$.
The overlap is between \emph{averages}. A single pair of labels might
never meet in both windows.

\paragraph{Two tests of the third color.}
For $0\le g\le1$, write $\langle g,Kg\rangle=\int g(x)K(x,y)g(y)\,dx\,dy$.
The cell inequality with $i=3$ gives
\[
 \langle g,V_3g\rangle\ge C^{-2}\langle g,D_3g\rangle^2
          \ge u\left(\int g\right)^4 ,
\]
because $\langle g,Q_3g\rangle\le C^2$. Write
$S(x,x')=\int F(x,y)F(x',y)\,dy$.
Test first with $F(\cdot,y)$ and integrate over $y$ to get
$\int V_3S\ge u(\int F)^4$ by convexity. Test again with
$g(y)=F(x,y)F(x',y)$, multiply by $V_3(x,x')$, then integrate.
The density of four cross edges in $F$ and two within-side edges in $V_3$
satisfies
\begin{align*}
 &\int V_3(x,x')V_3(y,y') F(x,y)F(x',y)F(x,y')F(x',y')\,dx\,dx'\,dy\,dy'\\
 &\hspace{10mm}\ge u\int V_3S^4\ \ge\ u\left(\int V_3S\right)^4
       \ \ge\ u^5(a/2)^{16},
\end{align*}
since $\int V_3\le1$. Label $(x,y,y',x')$ by $(1,2,3,4)$.
Replacing the four cross edges by their required colors costs a factor
$b^4$. Replacing all six $V_i$ by $W_i$ loses at most $6\eta$ by
conditioning on the other two vertices. Thus the density is at least
$t(d)/2$. Without a distinct copy two of four original labels must agree,
of probability at most $6/s$, even after splitting intervals. So $s\le12/t(d)$.

Finally $t(d)=2^{-224}d^{-48}(\rho/C)^{162}$. For large absolute $A$,
$X=AdC/\rho$ satisfies $XL,12/t(d)\le2^{2^X}$, since
$\log_2 L=O(1/\eta^2)$ is polynomial in $d,C/\rho$.
Each of the $N$ steps adds at most two to $\ls X$, giving
$\ls s\le\ls(AC/\rho)+2N+2=O((C/\rho)^2)$. This proves Lemma~\ref{lem:finite}.
\section{How many affine paths can remain unique?}\label{sec:affine}
Let $q$ be prime and $2\le k<q$. Use $k+1$ layers of $q$ vertices and
paths in the forward DAG or its undirected version given by
\[
              P_{a,b}=\big((i,a+ib)\big)_{i=0}^k,
              \qquad (a,b)\in\F_q^2 .
\]
Include the edges used by these paths. Missing edges may be added at
arbitrarily high prices. Two layer values determine a line. Distinct
lines meet at most once and never share an edge. Every line is shortest
with unit lengths. For all $q^2$ demands the support has $kq^2$ edges,
yet keeping one relay per interior layer uses only $2q+k-2$ edges.

\begin{proposition}[Consistency benchmark, cf.~\cite{BWfull}]\label{prop:baseline}
In the segment model for undirected graphs, DAGs and general digraphs,
both $C,T$ have order $n+\min\{p\sqrt n,n\sqrt p\}$ for all feasible $p$.
With ordered consistency in digraphs both are $\Theta(n^{3/2})$ at
$p=\Theta(n)$.
\end{proposition}
\begin{proof}
The upper bounds are the claimed-tail counts. For $p\le\sqrt n$ use a
chain and distinct subpaths including the full chain.
For $\sqrt n<p\le n$ choose a prime $\sqrt n/2<q\le\sqrt n$ by Bertrand's
postulate, take $k=q-1$, and use $\min(p,q^2)$ lines. If necessary add
distinct proper subpaths from these lines. All their nontrivial endpoint
pairs are private to a line, giving $q^2\binom q2\ge n$ available pairs
for large $n$. For $n<p\le n^2/64$ take $\sqrt p\le q<2\sqrt p$ prime,
$k+1=\lfloor n/q\rfloor$ and $p$ lines. Then $k=\Theta(n/\sqrt p)$.
For larger $p$ take $p$ unit edges or arcs, forward in a total order for a DAG.
Use isolated vertices as needed. These choices give the stated lower bounds.
\end{proof}

\begin{theorem}[All translates]\label{thm:directions}
The largest number of directions $b$ for which all $q$ translates in
each direction can be simultaneously uniquely shortest is
$1+\lfloor(q-1)/k\rfloor$.
\end{theorem}
\begin{proof}
Let $C_b$ be the average cost of the translates of direction $b\in S$.
Take a maximizer $b_0$, and put $B=(S-b_0)\setminus\{0\}$.
A nonempty zero sum $c_1+\cdots+c_j=0$ from $B$, repetitions allowed,
$j\le k$, gives competing routes for $b_0$ with steps $b_0+c_i$ padded
by $k-j$ copies of $b_0$. Average over uniform starts and permutations
of the labelled steps. Each layer sees a uniform position, so the average
cost is $((k-j)C_{b_0}+\sum_i C_{b_0+c_i})/k\le C_{b_0}$. Every competitor
differs, contradicting uniqueness. Thus $(k-1)(B\cup\{0\})$ avoids $-B$.
By Cauchy--Davenport~\cite{Davenport},
$q\ge\min(q,1+(k-1)|B|)+|B|$, proving the bound.

Conversely set $d=\lfloor(q-1)/k\rfloor$ and price each step $b=0,\dots,d$
at $1+kd^2+b^2$. Forward competitors to $P_{a,b}$ have integer step sum
$kb$ since $kd<q$. Their excess is $\sum_i(b_i-b)^2$.
An undirected backtrack adds at least two base charges, more than all
possible savings. Give unused edges cost above every selected path.
\end{proof}

\subsection{Arbitrary deletions of translates}
The all-translates hypothesis is consequential. With $p'=q|S|$ and
$n\ge(k+1)q$, Theorem~\ref{thm:directions} gives
$k^3p'\le2k^2q^2\le2n^2$ and hence $kp'\le2^{1/3}(np')^{2/3}$.
Taking $k=\lfloor\sqrt q\rfloor$ and all allowed directions from the
construction gives $p'=\Theta(n)$ and $\Theta(n^{4/3})$ forced edges
for $n=(k+1)q$. To allow arbitrary deletions we return to the matchings.

\begin{theorem}[Arbitrary affine subfamilies]\label{thm:subsets}
Let $3\le k<q$ and $\gamma=\lfloor k/3\rfloor/q$.
Every simultaneously uniquely shortest subfamily of the $q^2$ lines
has at most $100q/\gamma^3$ members. For $k=\Theta(q)$ this is tight up
to constants.
\end{theorem}
\begin{proof}
Color two lines by the window of their meeting, using the first three
successive intervals of $\gamma q$ layers, starting at layer zero.
All are before the terminal layer. For a window $I$, the adjacency
matrix is $\sum_{i\in I}(q\Pi_i-\mathrm{Id})$, where $\Pi_i$ averages
over lines with the same value at $i$. The constant eigenvalue is
$|I|(q-1)$. On the mean-zero subspace the projections have pairwise
orthogonal images, since values at two distinct layers run once through
$\F_q^2$. Thus other eigenvalues are $q-|I|$ or $-|I|$. For any two
sets of lines $U,V$ the ordered edge count satisfies
\[
   \bigl|e_I(U,V)-\gamma(1-1/q)|U|\,|V|\bigr|\le q\sqrt{|U|\,|V|},
\]
by decomposing indicators along the constant and mean-zero subspaces.

For a target set $V$, take as $U$ the lines with fewer than
$\gamma|V|/4$ neighbors of a specified color in $V$. Then
$|U|\le16q^2/(\gamma^2|V|)$.
Start four candidate sets at the same given family of size $z>100q/\gamma^3$.
At the first three choices, respectively, all current sets have size at
least $z,\gamma z/4,\gamma^2z/16$. If there are $r$ remaining target
sets and the minimum size is $m$, a good choice exists whenever
$m>4\sqrt r\,q/\gamma$. The three bounds satisfy this for $r=3,2,1$.
After choosing a line, restrict each remaining set to its required
neighborhood. Loops are absent, so labels stay distinct.
Every meeting has different departing edges. Lemma~\ref{lem:swap}
now contradicts uniqueness. For the lower bound take the $q$ disjoint
translates of one direction and price all other edges high.
\end{proof}

\paragraph{Scope.}
The logarithmic and iterated logarithmic estimates leave a gap above the
$n^{4/3}$ example. The calculation for all translates uses uniformity in
each layer and cannot supply a bound for an arbitrary weighted graph.
Appendix~\ref{sec:cut} derives a separate cut-norm estimate, with a
weaker exponent, to isolate the effect of the logarithmic potential.
Appendix~\ref{sec:flow} describes the same exchanges by transport across
arc cuts. Appendices~\ref{sec:entropy} and~\ref{sec:grid} study a different
quantity, the number of possible complete route systems.

\appendix
\section{A second proof using cut discrepancy}\label{sec:cut}
We give the argument with a fixed energy increment, both to supply the
product test used in the finite partition proof and to quantify the
loss from replacing six edges one at a time. This appendix is independent
of the logarithmic potential in Lemma~\ref{lem:embed}.

\subsection{From rectangles to two functions}
Let $K$ be an integrable real kernel on a probability space and
$f,g$ measurable with values in $[0,1]$. Write $A_t=\{x:f(x)>t\}$,
$B_r=\{y:g(y)>r\}$. Absolute integrability follows by domination by $|K|$.
The following layer-cake calculation has no sign restriction on $K$:
\begin{align*}
 \left|\iint K(x,y)f(x)g(y)\,dx\,dy\right|
 &=\left|\iint K(x,y)\left(\int_0^1\one_{A_t}(x)\,dt\right)g(y)\,dx\,dy\right|\\
 &=\left|\iint K(x,y)\int_0^1\!\!\int_0^1
              \one_{A_t}(x)\one_{B_r}(y)\,dt\,dr\,dx\,dy\right|\\
 &=\left|\int_0^1\!\!\int_0^1
          \iint K(x,y)\one_{A_t}(x)\one_{B_r}(y)\,dx\,dy\,dt\,dr\right|\\
 &=\left|\int_0^1\!\!\int_0^1\int_{A_t\times B_r}K\,dt\,dr\right|\\
 &\le\int_0^1\!\!\int_0^1\left|\int_{A_t\times B_r}K\right|\,dt\,dr\\
 &\le\int_0^1\!\!\int_0^1\norm K_{\cut}\,dt\,dr\\
 &=\norm K_{\cut}.
\end{align*}
The same equalities hold with normalized finite sums in $x,y$.
When one factor on edge $ik$ of a simple graph is replaced, condition on
all labels except $i,k$. The remaining factors are a constant in $[0,1]$
and two functions of the separate labels with values in $[0,1]$.
Consequently each replacement costs at most the cut norm of its difference.
The argument requires only one tested factor on any pair.

\subsection{Fixed increments}
Use the hypotheses and notation $H,D$ of Lemma~\ref{lem:embed}.
Assume also that each vector is coordinatewise nonnegative, as is true in
both applications. Set $\tau=D^6/100$ and $N=\ceil{7/\tau^2}$.
We prove that a copy exists whenever
\begin{equation}\label{eq:second}
                  s\ge (H/\tau)\tau^{-N}.
\end{equation}
Start from all labels and replace $S$ by any $U\subseteq S$ with
$|U|\ge\tau|S|$ and $E(U)>E(S)+\tau^2$.
For the first $N$ steps the size would stay at least $H/\tau$ and
$E(S)\le3(1+\tau)<6$. Hence the process stops strictly before $N$ steps.

Write $b=|S|$, $\mu=\mu_S$, $d_j=\norm{\mu^j}^2$ and
$e_U=b^{-1}\sum_{i\in U}(z_i-\mu)$ for the final set.
For $\alpha=|U|/b\in[\tau,1-\tau]$, the variance identity and stopping
criterion applied to both parts yield
$\alpha\norm{\mu_U-\mu}^2\le\tau^2$, whence $\norm{e_U}\le\tau$.
If $\alpha<\tau$, dropping the nonpositive cross term gives, in each color,
\[
 \norm{e_U^j}^2\le
   \alpha^2+\alpha H/b+\alpha^2 d_j
   \le(3+\tau)\tau^2 ,
 \qquad D\le d_j\le1+\tau .
\]
For $\alpha>1-\tau$ use $e_{S\setminus U}=-e_U$.
Thus $\norm{e_U^j}\le2\tau$ for all $U$.

Let $A_j$ be the Gram matrix with its diagonal zeroed on $S$ and
$p_j=d_j-H/b$ its average. For $\beta=|V|/b$,
\begin{align*}
 b^{-2}\sum_{i\in U,k\in V}(A_j(i,k)-p_j)
 &=\alpha\ip{\mu^j}{e_V^j}+\beta\ip{\mu^j}{e_U^j}+\ip{e_U^j}{e_V^j}\\
 &\quad+\frac Hb\left(\alpha\beta-\frac{|U\cap V|}{b}\right).
\end{align*}
The absolute value is at most $4\tau\sqrt{1+\tau}+4\tau^2+\tau<6\tau$.
The $A_j$ and $p_j$ all lie in $[0,1]$. On four independent uniform labels
take the product of the six entries prescribed by the matchings.
Replacing each by the appropriate $p_j$ in turn shows that the expectation
is at least
\[
         (D-\tau)^6-36\tau\ge D^6(0.99^6-0.36)>0 .
\]
All diagonals vanish. Every contributing quadruple therefore uses four
distinct labels. This proves~\eqref{eq:second}.

\subsection{Explicit inversion with a double logarithm}
For this alternative proof let $R\ge R'_0=\exp(e^{32})$, $L=\ln R$,
$w=(\ln L)/L$. In the segment case take $h=\ceil{2\sqrt n\,w^{1/24}}$,
$H=h$. In the general directed case use the deletion argument of
Section~\ref{sec:inversion} with $d=w^{-1/36}/2\ge1$,
$h=\ceil{n^{2/3}/d}$ and $H=h/B$.
The lower bounds $h^2/n$ and $1/(2d^3)$, respectively, allow the same
choice $D=4w^{1/12}\le1$. In particular,
\begin{align*}
 \tau^{-2}&=\frac{10^4 L}{2^{24}\ln L},\\
 \ln(1/\tau)&=\ln 100-12\ln2+\tfrac12(\ln L-\ln\ln L)
                     \le\tfrac12\ln L,\\
 (1+\ceil{7/\tau^2})\ln(1/\tau)
 &\le(9/\tau^2)\tfrac12\ln L
     =\frac{45000}{2^{24}}L<L/2 .
\end{align*}
Consequently $s\le H\sqrt R$ for the long routes. The same two subfamily
counts give $O(n+p\sqrt n\,w^{1/24})$ and $O(n+pn^{2/3}w^{1/36})$
with the respective choices of $R$. Here $L\le2\ln n$ absorbs rounding.
Below $R'_0$ the elementary estimates apply. This independently recovers
the double-logarithm improvement and explains why the potential argument
in the main proof can avoid it.

\section{Mixed shortest-path requirements across an arc cut}\label{sec:flow}
In a directed graph let $P_i$ be $p$ designated simple paths. A subset
$J\subseteq[p]$ must be uniquely shortest. All other demands allow ties.
Keep only used arcs $E$, since unused arcs can later be assigned weights
above the maximum designated cost. Write $B_{uv}=\mathbf e_u-\mathbf e_v$
for the column of the incidence matrix $B$ of arc $uv$.
Put $f_i^0=\chi(P_i)$, $f_0^0=0$, $c_e=\sum_{i=1}^p f_{ie}^0$ and
\[
 \cF=\left\{f\ge0:
 Bf_i=Bf_i^0\ (0\le i\le p),\
 \sum_{i=0}^p f_{ie}=c_e\ (e\in E)\right\}.
\]
Commodity zero is an auxiliary circulation. In the all-strict case the
criterion below is a version of multiflow rigidity~\cite[Theorem~3.5]{B19}.

\begin{proposition}\label{prop:mixed}
Common positive arc lengths realize the mixed requests if and only if
every $f\in\cF$ satisfies
\begin{equation}\label{eq:mixed}
                    f_0=0,\qquad f_i=f_i^0\quad(i\in J).
\end{equation}
\end{proposition}
\begin{proof}
Each ordinary commodity decomposes into one unit of simple paths and
nonnegative cycles. Its cost is at least the designated cost, with equality
excluding cycles and forcing the designated path for a strict commodity.
Since the summed cost is fixed, commodity zero must vanish and all those
equalities hold.

Conversely let $Q$ range over other simple paths with the same endpoints
as $P_i$. By scaling, mixed feasibility is equivalent to the finite system
in unrestricted real variables $w$
\[
  w_e\ge1,\qquad
  \ip{w}{\chi(Q)-\chi(P_i)}\ge\one[i\in J]\quad(i,Q).
\]
Indeed, any positive solution of the original comparisons has finitely many
strict positive gaps and positive lengths, which can all be scaled to at least
one. If infeasible, Farkas' lemma gives nonnegative multipliers
$\lambda_{iQ},z_e$ with
\[
 z=\sum_{i,Q}\lambda_{iQ}(\chi(P_i)-\chi(Q)),\qquad
 \sum_e z_e+\sum_{i\in J,Q}\lambda_{iQ}>0 .
\]
Scale all multipliers by the same positive factor so that every
$\sum_Q\lambda_{iQ}\le1$. Reroute $\lambda_{iQ}$ units along $Q$ and
keep the rest on $P_i$. Set $f_0=z$. We have $Bz=0$ and the prescribed
total arc usages. If $z\ne0$ this violates~\eqref{eq:mixed}. Otherwise
some strict request changes, since every different simple competitor uses
an arc outside the original path. This also violates~\eqref{eq:mixed}.
\end{proof}

\subsection{An arbitrary bipartition of the arcs}
Write $E=L\sqcup R$ and $B_D$ for the restriction to columns in $D$, keeping
all vertex rows. Define
\[
 \mathcal Q_D=\left\{\big(B_D(f_{i,D}-f^0_{i,D})\big)_{i=0}^p:
  f_{i,D}\ge0,\ \sum_{i=0}^p f_{ie}=c_e\ (e\in D)\right\}.
\]
This is the translated linear image of a product of scaled simplices.
Its support function at $y=(y_0,\ldots,y_p)$ is
\[
 h_D(y)=\sum_{e\in D}\left(c_e\max_i\ip{y_i}{B_e}
                   -\sum_i f^0_{ie}\ip{y_i}{B_e}\right),
\]
by assigning each arc independently to a maximizing commodity.
Use the cycle rank $r(D)=|D|-\operatorname{rank} B_D$.

\begin{theorem}[Interface dimension]\label{thm:flow}
The attainable left changes are precisely
$\mathcal Q_L\cap(-\mathcal Q_R)$. They lie in a space of dimension at most
$p(r(E)-r(L)-r(R))$. For any such $q$ the corresponding feasible flows
are the product of the two fibers at $q,-q$.
\end{theorem}
\begin{proof}
The two sides share only their opposing net changes. Each $q_i$ belongs to
$I=\operatorname{im} B_L\cap\operatorname{im} B_R$, and $\sum_i q_i=0$
by the total arc usages, so $q_0$ is redundant. Since the sum of the two
column spaces is $\operatorname{im} B$,
\[
 \dim I=\operatorname{rank}B_L+\operatorname{rank}B_R-\operatorname{rank}B
       =r(E)-r(L)-r(R).
\]
Equivalently, $I$ consists of vectors supported at common boundary vertices
summing to zero on every weak component of each side. Incidence columns of
a spanning tree generate the zero-sum vectors on a component. This proves
the description and the bound, regardless of how often a path crosses.
\end{proof}

For all-strict requests the intersection must be $\{0\}$ and both fibers
there must be singletons. These conditions are sufficient by
Proposition~\ref{prop:mixed}. In the mixed case one checks the coordinates
in~\eqref{eq:mixed} on both fibers for \emph{every} intersection value.

\subsection{Transport across topological prefixes}
In a DAG commodity zero vanishes. Fix any topological order. For a prefix
$A$ use the actual arcs $e$ leaving $A$ as columns of a table $X_{ie}$,
one row per ordinary commodity. Column sums are $c_e$. A row sums to
one if its demand crosses the prefix and zero otherwise, by summing
conservation over $A$. To obtain the left polytope of tables, impose
the total arc usages and nonnegativity on internal and crossing arcs,
and the commodity balances at prefix vertices. Impose the corresponding
constraints at suffix vertices for the right polytope.

\begin{corollary}
A prescribed routing on a DAG is simultaneously uniquely shortest for
some positive weights if and only if at every prefix the two table
polytopes intersect in the designated table alone.
\end{corollary}
\begin{proof}
Equal tables glue to a feasible flow since every crossing arc has the
same commodity allocation on both sides. A different table gives a changed
flow. Conversely, any changed flow differs on some arc. The prefix ending
at its tail detects this change. Apply Proposition~\ref{prop:mixed}.
\end{proof}
One must retain a single column for an actual arc even if it carries many
units. Distinguishing artificial copies would allow permutations that change
no commodity flow.

\section{Counting complete path systems}\label{sec:entropy}
We now count systems themselves, independently of the union-size bounds.
On a labelled graph take a route for every pair. In the undirected convention
a route for $\{u,v\}$ is read backwards from $v$. In the bidirected convention
routes for $(u,v)$ and $(v,u)$ may differ and only ordered consistency is
required. In both conventions every contiguous subpath must be the chosen
route for its endpoints. Write $\mathsf C,\mathsf T,\mathsf U$ for the
numbers of consistent systems, consistent systems realizable allowing
ties, and uniquely realizable systems, respectively. These are counts,
distinct from the extremal quantities of Section~\ref{sec:models}.
On the complete graph let $s=\binom n2$ or $s=n(n-1)$, as appropriate.
All logarithms in this appendix are natural.

\begin{theorem}\label{thm:entropy}
In either convention, for $\mathsf X\in\{\mathsf C,\mathsf T\}$,
\[
 \ln\mathsf X=s(\ln n-\ln\ln n-1-\ln2)+o(s),
 \qquad \ln\mathsf U=\Theta(n^2).
\]
Under uniform sampling from either of the first two classes, with probability
tending to one, $(1+o(1))s/\ln n$ pairs go directly. There is a set of
$(1+o(1))n/(2\ln n)$ vertices, each of direct degree $n-o(n)$
(both in-degree and out-degree in the ordered model), incident to all but
$o(s/\ln n)$ direct pairs. All but $o(s)$ pairs use a two-edge route
through one of those vertices. After deleting $o(s)$ demands all retained
routes are simultaneously shortest with ties allowed.
\end{theorem}

Cizma and Linial~\cite[Theorems~3.4 and 5.1]{CL} obtained the common
undirected leading term and the quadratic order for strict systems.
Their encoding by interior vertices motivates the argument below.
The constant-order expansion per pair still does not determine the limit
of $\mathsf T/\mathsf C$.

\subsection{Lower bound and the strict count}
Put $b=\ln n$. Choose $h=\lfloor n/(2b)\rfloor$ hubs. Give edges or arcs
incident to hubs length one, all others length three. All hub-incident pairs
go directly. Between ordinary vertices independently choose a two-step
route through any hub. All choices are shortest, and each proper subpath
is a direct choice. The fraction of ordinary pairs is
$(n-h)(n-h-1)/(n(n-1))=1-1/b+O(1/b^2)$, so
\[
 s^{-1}\ln\mathsf T\ge(1-1/b+O(1/b^2))\ln h
                  = b-\ln b-\ln2-1+o(1).
\]

For a strict system record the set $E_0$ of pairs whose route is a single
edge. For every remaining pair $(u,v)$ choose an interior vertex $a_{uv}$
and store only the sum
\[
 Z=\sum_{(u,v)\notin E_0}
       (\mathbf e_{u,a_{uv}}+\mathbf e_{a_{uv},v}).
\]
Use unordered coordinates in the undirected case. If another system gives
the same records, take the dot product with the first system's distances.
The first sum equals the total distance over nondirect pairs. Every term
of the second representation is bounded below by the corresponding
distance, so there is equality for each pair. Uniqueness forces the second
split vertex to lie on the first route. Induction on the number of edges
of the first route identifies both shorter subpaths and hence the whole
route, with direct pairs as base. The vector has mass at most $2s$,
so $\mathsf U\le2^s\binom{3s}{s}$ by stars and bars.

For a lower bound fix one center, give its spokes length two and choose
all other lengths independently from $\{3,5\}$. Each ordinary pair then
uniquely prefers the direct route or the two spokes, respectively.
All other competitors cost at least six. Thus
$\mathsf U\ge2^{s-O(n)}$. The same construction works with separate
oriented arcs.

\subsection{How long routes force other records}\label{sec:free}
Let $k=|E_0|$. Every edge on a chosen route belongs to $E_0$ by consistency.
A nondirect pair may be recorded by the neighbor at either specified end.
To decode, remove that one edge and recurse on the remaining pair,
reversing an undirected answer when necessary. For genuine records the
length strictly decreases. Decoder failure on unrealizable records is
irrelevant for upper bounds.

Let $F$ contain every pair whose chosen route has at least two edges and
is obtained from a longer chosen route by removing exactly one end edge.
Write $f=|F|$. We show how to omit $\lfloor f/54\rfloor$ neighbor entries.
For each $D\in F$ fix a parent route $P$ and its other truncation $B$.
For example, if
\[
 P=(u,y,\ldots,z,v),\qquad B=P[y,v],\qquad D=P[u,z],
\]
the first neighbor $y$ of $P$ identifies the pair $B$.
Reading $B$ at $v$ gives $z$, so the neighbor $y$ of $D$ at $u$ is
determined. For the opposite truncation swap reading ends. Directed arcs
are always read in their actual orientation.

Independently label every pair by one of the three roles $P,B,D$ and by
one of its two ends, uniformly. The probability of getting the three roles
and the required end of $B$ is $1/54$ since the three pairs are distinct.
Fix a labeling meeting at least $f/54$ relations and retain exactly
$t=\lfloor f/54\rfloor$. A parent can be used only once, since its two
truncations must have distinct roles. A repeated $B$ has the same reading
end in every use. Mark used parents with the required end, store $B$ as
an ordinary record at its required end and omit the entries of the $t$
children $D$. The marked parent itself identifies the other truncation
from its recorded neighbor, so no matching between records is needed.
All omissions can be filled before recursive decoding.

\paragraph{Excluding large masks.}
The total number of possible endpoint-neighbor entries over all pairs and
both ends is at most $2nk$ by summing degrees. This holds for oriented arcs
by summing out-degrees at sources and in-degrees at targets.
For $k\ge1000s/b$, after the mask is fixed, the arithmetic-geometric mean
bound on the product of the list sizes, with $u=k/s$, gives log cost per
pair at most
\[
 (1-u)\ln\frac{2nu}{1-u}
 \le b-\ln b+\ln(ub)-ub+2\ln2.
\]
Here $-u\ln u-(1-u)\ln(1-u)\le\ln2$ and $u=1$ uses a limit.
Even allowing $2^s$ masks, $\ln(ub)-ub$ decreases for $ub\ge1000$, so
the result falls below $b-\ln b-\ln2-1$ by an absolute constant.

If $f\ge1000s/b$, allow sixteen instructions per pair to mark direct
pairs, ordinary records at either end, parents at either end, and omitted
records. For a fixed instruction table there remain $q=s-k-t$ neighbor
entries with total list size at most $2nk$. With $v=k/(s-t)$,
\begin{align*}
 s\ln16+q\ln(2nk/q)
 &=s\ln16+(s-t)(1-v)\ln\frac{2nv}{1-v}\\
 &\le s\ln16+(s-t)(\ln(2n)-1-\ln\ln(2n)+\ln2).
\end{align*}
The last step uses $\ln x-x\le-1$ with $x=v\ln(2n)$ and the same entropy
bound as above. For $q=0$ the neighbor cost is zero. The saving from $t$
is at least $(1000/54-o(1))s$, exceeding the instruction cost and the
constant gap. Thus each exceptional class has exponentially small
probability under either distribution, by the lower bound for $\mathsf T$.

\subsection{Counting at both ends without paying an extra bit}
Assume $k,f\le1000s/b$. Recording both masks $E_0,F$ costs
$O(s\ln b/b)=o(s)$ in natural logarithms by
$\binom sj\le(es/j)^j$. Mark vertices of degree at least $n/b^{1/3}$
in $E_0$, using total in- and out-degree in the ordered case. Call their
set $H$. Then $|H|\le2kb^{1/3}/n=O(n/b^{2/3})$.

For each nondirect pair concatenate the following lists in a fixed order.
An index identifies its group, end and neighbor. No extra bit is charged.
\begin{itemize}
\item Take the smaller of the two lists of marked direct neighbors at the
two ends, resolving ties by label. Use out-neighbors at a directed source
and in-neighbors at a directed target. If the two actual neighbors on the
route are marked, this list contains a valid record.
\item Include all unmarked first neighbors $y$ of $u$ with
$(u,y)\in E_0$ and $(y,v)\in E_0\cup F$, and the corresponding final
neighbors at $v$. Removing one edge of the route proves this covers
every remaining case.
\end{itemize}
The first group has total length at most $n(k+|H|^2)/2$. Indeed, replace
each minimum by the average. A direct edge or arc is counted once for
each marked end, so only those internal to $H$ can contribute twice.
For the second group enumerate the remaining pair in $E_0\cup F$ first.
At its unmarked vertex there are at most $n/b^{1/3}$ incident options.
Allowing for both ends and orientations gives total length at most
$4(k+f)n/b^{1/3}$. Thus for a uniform positive $\epsilon_n=O(b^{-4/3})$
the combined total is at most $W=n(k+\epsilon_n s)/2$.

Put $u=k/s$, $x=b(u+\epsilon_n)$, $N=s-k$. The product of the $N$ list
sizes has log cost per pair bounded by
\begin{align*}
 \frac Ns\ln(W/N)
 &=(1-u)\ln\frac{n(u+\epsilon_n)}{2(1-u)}\\
 &=b-\ln b-\ln2+\ln x-x+o(1)\\
 &\le b-\ln b-\ln2-1+o(1).
\end{align*}
The error is uniform since $u\le1000/b$, $b\epsilon_n=o(1)$ and
$u|\ln(u+\epsilon_n)|\le u|\ln u|=o(1)$ for large $n$.
Adding the two exceptional classes proves the claimed expansion.

\subsection{Stability of the count}\label{sec:typical}
A class with a fixed positive loss per pair has vanishing probability in
either model. Thus $\ln x-x$ must approach $-1$, forcing $kb/s\to1$
in probability. We next show $fb/s\to0$.

Reuse the $t$ omissions of Section~\ref{sec:free}, recording only the
roles and reading ends of the at most $3t$ participants. The logarithm of
the number of such markings is $O((s/b)\ln b)=o(s)$.
For the $a\le2t$ distinct parents and other truncations allow $n$
neighbors each. The $N-a-t$ remaining pairs can use the earlier combined
lists of total length at most $W$. Relative to the cost $N\ln(W/N)$
the change is at most
\begin{align*}
 &a\ln n+(N-a-t)\ln\frac W{N-a-t}-N\ln\frac WN+o(s)\\
 &\quad\le a\ln n-(a+t)\ln(W/N)+a+t+o(s)\\
 &\quad=-t\ln n+o(s).
\end{align*}
Here $(N-r)\ln(N/(N-r))\le r$ and $\ln(W/N)=b-\ln b+O(1)$
on the already typical range $k\asymp s/b$.
For $f\ge\varepsilon s/b$ with any fixed $\varepsilon>0$, the loss is
at least $(\varepsilon/54-o(1))s$, as required.

For subsequent counts one may choose deterministic tolerances decreasing
to zero sufficiently slowly that $k\sim s/b$ and $f=o(k)$ hold uniformly
outside an exceptional set of vanishing probability. To see this, choose
successive starting sizes for tolerance and exceptional probability both
$1/j$ and use the corresponding step sequence.

Fix both masks again. Encode routes of length at least three from their
first end (the smaller label when unordered), leaving a pair in $F$.
This gives at most $2nf=o(nk)$ choices in total. A two-step route may be
encoded by its middle vertex. The total number of these choices is at most
\[
 Z=\sum_i\binom{d_i}2\quad\text{or}\quad
 Z=\sum_i d_i^+d_i^- ,
\]
respectively, with degrees in $E_0$. Concatenate these two types of lists.
Put $a_i=d_i$, $K=k$ in the unordered convention, and
$a_i=(d_i^++d_i^-)/2$, $K=k/2$ in the ordered one. Then
$\sum_i a_i=2K$ and $Z\le(k/(2K))\sum_i a_i^2$.

Let $H=\{i:a_i\ge n/b^{1/3}\}$. Since $|H|^2=o(K)$, counting internal
edges twice gives $\sum_{i\in H}a_i\le K+o(K)$, and
$\sum_{i\notin H}a_i^2\le2Kn/b^{1/3}=o(nK)$. Hence
$Z\le nk/2+o(nk)$. If $Z\le(1-\varepsilon)nk/2$, applying the
arithmetic-geometric mean to the combined lists loses
$(-\ln(1-\varepsilon)+o(1))s$ relative to the previous upper bound.
Consequently a typical system has
\[
 Z\sim nk/2,\qquad
 \sum_{i\in H}a_i\sim K,\qquad
 \sum_{i\in H}a_i(n-a_i)=o(nK).
\]
Indeed the upper bound $\sum_{i\in H}a_i^2\le n\sum_{i\in H}a_i$
must be asymptotically tight.

For any fixed $\varepsilon>0$, vertices of $H$ with $a_i<(1-\varepsilon)n$
carry only $o(K)$ mass. Choose a slowly vanishing deterministic threshold
as before to obtain $H'\subseteq H$, determined by the direct mask, with
each $a_i\ge(1-o(1))n$ and $\sum_{i\in H'}a_i\sim K$.
Then $|H'|\sim K/n\sim n/(2\ln n)$. In the directed case both degrees
must approach $n$. Since internal edges number $o(k)$, all but $o(k)$
direct pairs touch $H'$.

The two-step options through vertices outside $H'$ and all longer options
together number $o(nk)$. Duplicate each such option once. The total list
length remains at most $nk/2+o(nk)$. A system using $\varepsilon s$ or more
of the exceptional options now has at least $2^{\varepsilon s}$ encodings,
each decoding to only one system. The resulting loss
$\varepsilon s\ln2-o(s)$ proves concentration on two-step routes through
$H'$. Finally retain every direct and two-step request, assigning length
one to $E_0$ and three to all other edges. A retained two-step request
has no direct edge of length one, so every retained route is shortest.
This proves Theorem~\ref{thm:entropy}.

\section{The square grid}\label{sec:grid}
Let $G_L$ be the nonperiodic $L\times L$ grid, $n=L^2$.
Use the all-pairs counts of Appendix~\ref{sec:entropy}.

\begin{theorem}
In the undirected grid and its bidirected version with ordered consistency,
$\ln\mathsf C,\ln\mathsf T=\Theta(n^2)$ and $\ln\mathsf U=\Theta(n\ln n)$.
\end{theorem}
\begin{proof}
A table of first neighbors costs at most $n(n-1)\ln4$ in logarithms.
For strict systems record the aggregate edge usages over all pairs. Two
strict systems with the same record agree, since under lengths for the
first any changed choice in the second strictly increases the total.
There are at most $4n$ coordinates with values at most $n(n-1)$ each.
This proves both upper bounds.

\paragraph{Two synchronized rails.}
Index rows and columns from zero. For $L\ge9$ take
$t=\lfloor(L+2)/5\rfloor$ bands consisting of rows $5i,5i+1,5i+2$
and columns $2,\ldots,L-3$, for $0\le i<t$. Traverse the bands in
alternating directions, starting from the left. Two disjoint rails use
the upper and lower rows. At a turn, the lower rail moves one step
outwards, three down, and one back, becoming the upper rail. The upper
rail travels two outwards, seven down, and two back, becoming the lower.
All rail edges cost one except the first edge of each inner turn, of
cost seven. Thus both turns cost eleven. Each rail has total length
$t(L-5)+11(t-1)<2n$. The two rail neighbors of a middle vertex $v$ have
the same cumulative length $\ell(v)$ from their respective starts.

\begin{center}
\begin{tikzpicture}[x=.38cm,y=-.38cm,font=\small]
 \foreach \r in {0,...,13}{
   \draw[black!18,thin] (0,\r)--(13,\r) (\r,0)--(\r,13);
 }
 \foreach \y in {1,6,11}{
   \foreach \x in {2,...,11}{
     \draw[black!60] (\x,\y) -- ++(0,-1) (\x,\y) -- ++(0,1);
     \fill[black!75] (\x,\y) circle(1.4pt);
   }}
 \draw[railA,line width=1.5pt] (2,0)--(13,0)--(13,7)--(1,7)--(1,10)--(11,10);
 \draw[railB,line width=1.5pt,dashed] (2,2)--(12,2)--(12,5)--(0,5)--(0,12)--(11,12);
 \draw[black,line width=2.5pt] (11,2)--(12,2) (2,7)--(1,7);
 \fill[white,draw=black,thick] (2,1) circle(2.8pt);
 \node[left] at (1.8,1) {$o$};
 \node[anchor=west,text=railA] at (15,1) {Rail 1 (solid)};
 \node[anchor=west,text=railB] at (15,2.6) {Rail 2 (dashed)};
 \node[anchor=west] at (15,4.5) {Black segments cost $7$};
 \node[anchor=west] at (15,6.1) {Each turn costs $11$};
 \node[anchor=west] at (15,8.3) {Open vertex $o$ permits a switch};
 \node[anchor=west] at (15,9.9) {Solid vertices are terminals};
 \node[anchor=west] at (15,11.5) {$L=14,\ t=3,\ d=29$};
\end{tikzpicture}

{\small Figure 3. A $14\times14$ instance. The light grid shows available
edges. Only the two vertical attachment edges at each middle vertex
belong to the core in addition to the two rails.}
\end{center}

Use the first middle vertex $o$ as a switch with two attachment costs
$5n$ each. The remaining $d=t(L-4)-1=\Theta(n)$ middle vertices are
terminals with both attachment edges costing $M=20n$. Extend the core
to a spanning forest of attachments by repeatedly adding one new vertex
and a unit edge to a reached vertex, starting with every core vertex as a
root. Thus each tree meets a single root. Give every other edge cost $10M$.
Even allowing attachments up to $21n$ below, every pair can be joined at
cost at most $2n+42n+4n+10n<10M$ by using the trees, rails and switch.
A core route cannot profit by crossing through a terminal, since the two
attachments cost at least $38n$, whereas its two rail neighbors can be
joined via $o$ at cost below $14n$.

\paragraph{Independent binary choices.}
Two distinct terminals $u,v$ have exactly two shortest routes, each along
one rail, of cost $2M+|\ell(u)-\ell(v)|$. A route changing rails pays
at least $10n$ extra and its horizontal progress in length coordinates is
at least $|\ell(u)-\ell(v)|$. Every proper subpath is uniquely shortest.
Indeed a subpath on one rail is unique there, and a subpath between a
terminal and a rail vertex has only one attachment on that rail and
cannot save by switching. The latter argument also follows by extending
a competing shortest subpath to a third shortest route for $u,v$.

First choose a consistent system on the core by a common infinitesimal
tie-breaking. A route between terminals cannot occur as a proper subpath
of another core route, since terminals cannot be internal vertices.
Thus independent replacements preserve consistency. For vertices in
distinct attached trees route through their roots, always adopting the
new root-to-root choice. Within a tree use the unique tree path. This
extension has consistent subpaths and preserves all shortest distances.
Therefore $\mathsf T\ge2^{\binom d2}$ or $\mathsf T\ge2^{d(d-1)}$,
respectively, with equal lengths in opposite directions allowed.

\paragraph{Encoding a permutation by strict comparisons.}
Take $r=\lfloor d/2\rfloor$ row terminals and $r$ further threshold
terminals. Given any permutation $\pi$ of $[r]$, add $2\pi(i)$ to the
attachment to rail one at row $i$, and $1-2j$ at threshold $j$.
All attachments at terminals still lie in $[19n,21n]$. The maximum
advantage from changing both attachments is at most $4r<4n$, below
the switch cost. Thus the comparison between row $i$ and threshold $j$
has cost difference, rail one minus rail two,
\[
                          2\pi(i)+1-2j .
\]
Exactly $r-\pi(i)$ thresholds choose rail one. Break all other ties by
multiplying integral prices by $2^{|E|+1}$ and adding distinct powers
$2^a$ for $0\le a<|E|$ to the undirected edges. This preserves all strict
comparisons, and paths for fixed endpoints have distinct edge sets.
Use the same lengths on opposite arcs in the bidirected model. The chosen
routes recover $\pi$, giving $\mathsf U\ge r!$ and the required logarithm.
\end{proof}

\section{Finite verification summary}\label{sec:checks}
Although all theorems in this paper are proved purely analytically without reliance on computer-assisted proofs, we additionally cross-checked the finite algebraic identities, exchange patterns, affine zero-sum tables, grid constructions, and clipping examples via standalone exact-arithmetic Python scripts accompanying the manuscript. The table below summarizes the verified finite test cases.

\begin{center}
\begin{tabular}{@{}lll@{}}
\toprule
Test & Instance & Exact result\\
\midrule
Common segments & Both orientations, lengths 1--8 & $1296$ pairs\\
Exchange & $3!$ orders, $2^3$ identifications & $48$ cases, $1344$ arc uses\\
Affine zero sums & $q=3,5,7,11$, all $2\le k<q$ & $18$ tables\\
Colored copies & $q=11,13,17$ & $62920,803088,4762720$\\
Grid terminal pairs & $L=9,14,19$ & $36,406,1711$\\
Grid permutations & Same grids, one example each & $r=4,14,29$\\
Layer-cake identity & Three labels, four levels & $4096$ tests\\
Clipping & $193$ labels, $C=2,\rho=1$ & $65$ clipped to $64$\\
\bottomrule
\end{tabular}
\end{center}

For instance, over $\F_{11}$ take $(a,b)=(0,0),(0,1),(1,7),(1,3)$
in this order. In the order $12,34,13,24,14,23$, their meetings occur
in layers $0,0,3,5,7,9$. The six chosen meetings occur in increasing
order on each path. The copy counts in the table use three equal windows
of $\lfloor q/3\rfloor$ layers and count ordered quadruples.
The cut checker separately verifies three families of layer-by-layer
transport tables and thirteen systems on cycles.

For the clipping check set $G_1=G_2=\J+zz^\top$ where $z$ has one
entry $8$ and $192$ entries $-1/24$. Its mean is zero and its second
moment is $1/3$. Use $G_3=\J+vv^\top$ with one entry $1$ in $v$ and
all others $-1$. The coarse partition has one cell and the fine
partition separates all labels. The first two squared energy increments
sum to $2/9<1/4$. The fine support of $G_3$ has two diagonal blocks.
Rational arithmetic verifies the two quadratic-form inequalities of
Section~\ref{sec:psd} and the expanded expression for $t(d)$ on this
example. These checks concern the finite identities. The universal
bounds and asymptotic constants follow from the proofs.
\end{document}